\documentclass[a4paper, 10pt, conference]{ieeeconf}

\usepackage{FG2027}

\FGfinalcopy %

\IEEEoverridecommandlockouts  %
\input{preamble}
\myexternaldocument{S-}{supplementary}

\def\FGPaperID{*****}

\title{\LARGE \bf
Validating Child Facial Valence in Classroom Video:\\
Temporal Pooling and Interpretable Features
}

\author{\parbox{16cm}{\centering
    {\large Tobias Hallmen$^1$, Jana Spear$^2$, Donna Bryce$^2$, Amadeus J. Pickal$^2$, Markus Dresel$^2$ and Elisabeth Andr\'e$^1$}\\
    {\normalsize
    $^1$ Chair for Human-Centered Artificial Intelligence, University of Augsburg, Germany\\
    $^2$ Department of Psychology, University of Augsburg, Germany\\
    \texttt{\{firstname.lastname\}@uni-a.de}}}
}

\begin{document}

\ifFGfinal
\thispagestyle{empty}
\pagestyle{empty}
\else
\author{Anonymous FG2027 submission\\ Paper ID \FGPaperID \\}
\pagestyle{plain}
\fi
\maketitle
{\let\thefootnote\relax\footnotetext{Corresponding author: Tobias Hallmen (tobias.hallmen@uni-a.de).}}{\let\thefootnote\relax\footnotetext{This work has been submitted to the IEEE for possible publication. Copyright may be transferred without notice, after which this version may no longer be accessible.}}

\begin{abstract}
  Automatic facial affect analysis could enable research on children's reactions to errors to scale from hand-coded samples to entire study programs. We process 10{,}402 tablet-webcam clips of children aged 8--10 receiving success and error feedback while learning in a digital environment, and validate frozen-backbone facial analysis against 5{,}243 clips from 518 children whose valence trained raters coded on a five-point scale. Our instrument, a compact fusion of an open-weight face model's expression probabilities and valence with 26 cues operationalizing the raters' own codebook, with its design chosen by nested cross-validation and rated under child-disjoint cross-validation, reaches Pearson's $r\!=\!.53$ ($\ccc\!=\!.45$; concordance correlation coefficient). A baseline using feedback condition alone, which the instrument never sees, reaches $r\!=\!.36$; the fusion adds information beyond condition, study and clip duration ($\Delta r\!=\!+.167$), remains informative within error clips, and transfers between two studies in both directions ($r\!=\!.50$ with the design selected on the source study alone). Temporal pooling matters: a frozen embedding's within-clip standard deviation predicts the ratings better than its clip mean ($\Delta r\!=\!+.095$). The codebook cues alone reach $r\!=\!.45$, with contributions readable in the raters' own terms. All models are open-weight and run locally on one consumer GPU for privacy protection. Per-frame valence streams extend the human clip-level analysis to trajectories: in both studies and across read-outs, a negative dip marks error feedback, occurring $1.17$--$1.41$ times more often after errors than after success. The pipeline thus approximates the program's human coding at scale and enables computing trajectory indices across the whole program, including studies without human coding.
\end{abstract}

\section{Introduction}
\label{sec:intro}

\begin{figure*}[t]
  \centering
  \includegraphics[width=\textwidth]{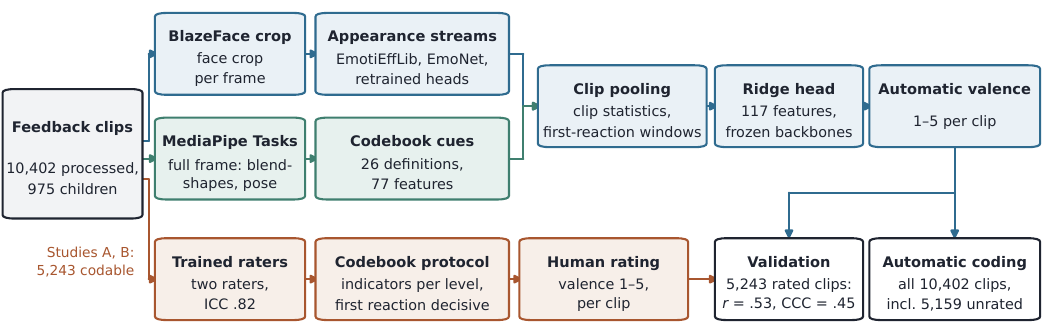}
  \caption{Two measurement paths over the same classroom clip. The camera path extracts per-frame appearance streams and codebook cues with frozen models, pools them per clip and maps them to the rating scale with a ridge head; the human path applies the raters' codebook. On the $5{,}243$ rated clips the two agree at $r\!=\!.53$, $\ccc\!=\!.45$ (\cref{sec:validation}); the validated camera path then codes the $5{,}159$ unrated clips.}
  \label{fig:pipeline}
\end{figure*}

How a child reacts to an error (frustration, indifference, or a quick recovery) predicts how the next minutes of learning unfold \cite{metcalfe2017learning,kluger1996effects,d2012dynamics,bryce2026tracing}. Such reactions can involve emotion regulation \cite{gross1998emerging}. The extent to which the negative affect that follows an error is regulated shapes whether the error becomes a learning opportunity \cite{metcalfe2017learning,blackwell2007implicit}. Learning environments that respond to these reactions first have to measure them, ideally as they unfold over time and not only at their first expression \cite{d2012dynamics,pickal2026multimodally}.

The state of the art is manual. In a recent study of primary-school children learning mathematics in a digital environment, two trained raters coded thousands of short webcam clips of post-feedback facial expressions on a five-point valence scale \cite{bryce2026tracing}; these ratings serve as the criterion here, and automatic facial coding is named there as the path to scale, contingent on demonstrating its validity for children. First automatic approaches prove promising: a behavioral index of adaptive error reactions derived from an adult in-the-wild valence model was related to knowledge acquisition \cite{pickal2026multimodally}. Our work validates frozen-backbone measurement of clip valence against the human coding and applies its per-frame streams, as an exploratory analysis, to that index.

We ran a complete automatic affect-measurement pipeline (\cref{fig:pipeline}) on the video corpora of a four-study research program on reactions to errors (10{,}402 processed feedback clips from 975 children) and validated it against 5{,}243 clips from 518 children coded by the program's trained raters. This in-the-wild school setting, which gives the data their ecological validity, is adversarial for face analysis: consumer webcams on classroom tablets, uncontrolled lighting, constant child motion, occluded and cropped faces, clips of a median under three seconds, and models whose training data underrepresent children's faces. A multi-model audit found that an adult-trained dimensional-affect model transfers poorly to child video ($\ccc\!\approx\!0.22$ for valence vs.\ $0.68$ in-domain) \cite{hallmen2026faceanywaymultimodelaudit}. The setting also constrains the toolchain: the recordings show minors in a protected school setting, may not be passed to third parties, which excludes e.g. cloud APIs, and no model may be trained on the raw video. All backbones are therefore pretrained and open-weight and run locally on one consumer GPU (RTX 4090), orchestrated by a file-based server \cite{hallmen2025discover}. Thus, the practical question arises: what do frozen, openly available backbones deliver once they are mapped to the rating scale and validated against in-population labels?

We answer it with four contributions:

\noindent\textbf{1. In-population validation and transfer} (\cref{sec:validation}). A compact fusion of off-the-shelf expression probabilities, valence and codebook cues on frozen backbones, its design chosen by nested cross-validation, agrees with the trained raters at $r\!=\!.53$, $\ccc\!=\!.45$ on held-out children. It adds information beyond what is known without video, keeps most of its agreement within error clips ($r\!=\!.44$), and transfers between studies ($r\!=\!.50$).

\noindent\textbf{2. Temporal pooling carries signal} (\cref{sec:validation}). The within-clip standard deviation of a frozen embedding predicts the ratings better than its clip mean (paired $\Delta r\!=\!+.095$), and adding both to the compact fusion gives no clear gain in ranking ($\Delta r\!=\!+.007$ $[-.009,+.024]$).

\noindent\textbf{3. The coding scheme as a model} (\cref{sec:validation}). Twenty-six cue definitions operationalizing the raters' codebook reach $r\!=\!.45$ alone, above a mean-pooled $1280$-d embedding ($\Delta r\!=\!+.035$ $[+.007,+.062]$) at a sixteenth of its width, and keep every prediction interpretable in the raters' own terms.

\noindent\textbf{4. Exploratory trajectory analysis} (\cref{sec:construct}). The per-frame streams make trajectory indices such as that of~\cite{pickal2026multimodally} computable for every processed clip, also in uncoded studies. In both studies and across read-outs, a negative dip marks error feedback ($1.17$--$1.41$ times more frequent than after success); reading such indices as regulation calls for annotating the trajectory itself.

\noindent Code, cue definitions and the fitted head are released at \repourl.

\section{Related Work}
\label{sec:related}

\paragraph*{Emotion regulation and its measurement} Emotion regulation comprises the processes, automatic or deliberate, by which individuals influence which emotions they have, when they have them, and how they experience and express them \cite{gross1998emerging}; habitual regulation strategies differ between individuals and relate to adjustment \cite{gross2003individual}. After errors, reactions that keep negative affect in check and the learner engaged count as \emph{adaptive} affective-motivational reactions \cite{pickal2026multimodally,spear2026causal}. Children learn early, and increasingly with age, to mask or replace a felt expression according to display rules \cite{ekman1969repertoire,saarni1984observational,cole1986children,zeman1996display}, so a visible reaction to an error is assumed to be already partly regulated, though less than in adults. Emotion is typically measured by self-report, observation or physiology, each with its own costs and blind spots \cite{mauss2009measures}. In classroom research on error reactions, observer coding of video is the reference, and its cost is what limits scale \cite{bryce2026tracing}.

\paragraph*{Facial affect models and their validity} Dimensional affect estimation is dominated by models trained on adult in-the-wild imagery such as AffectNet \cite{mollahosseini2017affectnet} and the Aff-Wild2/ABAW benchmark line \cite{kollias2021analysing}; representative systems include EmoNet \cite{toisoul2021emonet} and the multi-task EfficientNet family behind EmotiEffLib \cite{savchenko2021facial}, next to facial-behavior toolkits exposing FACS action units \cite{ekman1978facs,baltrusaitis2018openface,hu2025openface3}. The construct-validity critique of facial-expression inference \cite{barrett2019emotional} emphasizes context- and culture-dependence, and facial analysis of children in schools raises ethical and privacy questions \cite{stark2021ethics,andrejevic2020facial}.

\paragraph*{Children's faces and adult-to-child transfer} Posed child image sets (e.g. CAFE \cite{lobue2015child}, NIMH-ChEFS \cite{egger2011nimh}, Dartmouth \cite{dalrymple2013dartmouth}) and the in-the-wild CFEW \cite{tang2023cfew} support categorical recalibration, but \emph{spontaneous} child video data are scarce and challenging to produce and label: posed and induced video exists \cite{negrao2021child}, while LIRIS-CSE \cite{khan2019liris} and EmoReact \cite{nojavanasghari2016emoreact} carry clip-level labels (occurrence only, no intensity) whose temporal reference is unspecified; method work on child video is correspondingly thin \cite{abbasi2022statistical}. Running adult-trained models on children is a domain shift \cite{ganin2016domain,li2022deep}; with few target labels the cheap route is refitting a shallow head on frozen features \cite{yosinski2014transferable} rather than adapting the backbone, as in person-specific recalibration of facial behavior models \cite{chu2017selective}. A recent audit~\cite{hallmen2026faceanywaymultimodelaudit} quantifies that gap for the models used here: a state-of-the-art dimensional-affect model reaches only $\ccc\!\approx\!0.22$ for valence on child video (vs.\ $0.68$ in-domain), and no fine-tuning route recovers valence without in-population labels; refitting only the categorical head on posed child images recovers much of the categorical accuracy, with most of the gain reached with about 10--25 children (some 190 posed images, up-weighted to about 1.9k effective against an adult anchor) in its data-efficiency sweep.

\paragraph*{Affect-aware learning technology} Affect detection in tutoring systems and real classrooms has a long history \cite{d2012dynamics,whitehill2014faces,bosch2016using,gupta2016daisee,dhall2018emotiw}, typically validated against observer annotations collected for the purpose. Here the annotations, the coding scheme, the hypotheses, and a published automatic instrument \cite{bryce2026tracing,pickal2026multimodally} are all fixed in advance, which offers an unusual opportunity for protocol-aware validation: the documented coding protocol lets us examine alignment with the raters' first-reaction rule and information beyond the feedback condition, to which the raters were blind, which agreement statistics alone cannot.

\paragraph*{Weak temporal labels and measurement validity} A clip label describing one moment of a longer clip is a weak-supervision problem, formalized as multiple-instance learning \cite{maron1997framework} and handled in video by attention pooling \cite{ilse2018attention} or weakly supervised temporal selection \cite{wang2017untrimmednets,sikka2014classification}. Following the psychometric tradition \cite{cronbach1955construct,messick1995validity}, we complement such temporal pooling with an examination of construct validity: what the measure converges with, diverges from, and systematically excludes.

\section{Setting and Data}
\label{sec:data}

\begin{table}[t]
  \centering
  \footnotesize
  \setlength{\tabcolsep}{3.5pt}
  \begin{tabular}{lcccc}
    \toprule
     & A~\cite{spear2026causal,bryce2026tracing} & B~\cite{pickal2026multimodally,bryce2026tracing} & C~\cite{spear2026causal} & D~\cite{spear2026causal} \\
    \midrule
    Subject                       & Math   & Math   & Math   & German  \\
    Belief manipulation           & yes     & no      & yes     & yes     \\
    \midrule
    Children                      & 331     & 200     & 232     & 212     \\
    \quad with labelled clips     & 318     & 200     & --     & --     \\
    \quad in the group contrast   & 244     & --     & 229     & 201     \\
    Clips recorded                & 4{,}518 & 2{,}429 & 1{,}449 & 3{,}050 \\
    Processed clips               & 3{,}947 & 2{,}086 & 1{,}397 & 2{,}972 \\
    Labelled clips                & 3{,}157 & 2{,}086 & --     & --     \\
    Error clips in the index      & 1{,}838 & --     & 1{,}350 & 2{,}679 \\
    \midrule
    \multicolumn{5}{l}{\emph{Analysis use}} \\
    Validation (\cref{sec:validation})       & $\checkmark$ & $\checkmark$ &              &              \\
    Index group contrast (\cref{sec:construct}) & $\checkmark$ &              & $\checkmark$ & $\checkmark$ \\
    Error vs.\ success (\cref{sec:construct})   & $\checkmark$ & $\checkmark$ &              &              \\
    \bottomrule
  \end{tabular}
  \caption{The four studies of the program. \emph{Children} counts children with at least one processed clip; \emph{with labelled clips} those in the validation sample, \emph{in the group contrast} those with at least one error clip in the index sample. Labelled clips are those left after rater rejections. No analysis uses all four studies.}
  \label{tab:studies}
\end{table}

\paragraph*{Setting} Children aged 8--10 (grades 3 and 4) worked through a tablet-based learning environment in regular classrooms of German primary schools, within an ongoing research program on adaptive reactions to errors~\cite{bryce2026tracing,pickal2026multimodally}. After every practice item the environment displayed success or error feedback while the tablet's integrated webcam recorded a short clip of the child's face. Recording is bounded by the feedback screen, which the child dismisses at their own pace, so clip length \emph{is} feedback dwell time (median $2.4$\,s after success and $2.9$\,s after error feedback, with a long tail after errors, mean $4.1$\,s; per-study values in \cref{S-tab:corpus}).

\paragraph*{Studies} The program spans four studies (\cref{tab:studies}). Study~A manipulated children's beliefs about errors between an experimental and a control group, in the tradition of malleability-belief interventions \cite{blackwell2007implicit}; \cite{spear2026causal} documents its procedure. Study~B is an earlier study of the same program, with partially overlapping self-report instrumentation and no such experimental manipulation; it is the sample of~\cite{pickal2026multimodally}. Studies~C and~D apply the same manipulation to further learning content, Math in Study~C and German in Study~D, and carry no human coding. Success feedback occurred there as well, but only error-feedback recordings were available.

\paragraph*{Corpus and samples} Across the four studies, 975 children contributed $11{,}446$ recorded clips. We call a clip \emph{processed} once it has passed the full pipeline of \cref{sec:method} with a complete feature export; $10{,}402$ clips are processed. The other $1{,}044$ are $824$ clips the raters had rejected, which were never converted, and $220$ clips whose feature export failed (\cref{S-tab:corpusflow}). In Studies~A and~B, $6{,}491$ recorded clips entered human coding: the raters rejected $1{,}248$ as uncodable (the $824$ unconverted clips and $424$ processed Study-A clips) and labelled the other $5{,}243$, all processed, from 518 children. Two analysis samples are drawn from this corpus and never pooled. The validation (\cref{sec:validation}) uses the $5{,}243$ labelled clips, after both feedback types ($2{,}091$ after error, $3{,}152$ after success feedback). The index application (\cref{sec:construct}) uses error clips only, since the index was defined on reactions to error feedback \cite{pickal2026multimodally} and Studies~C and~D offer no others: every processed error-feedback clip of Studies~A, C and~D in which a face is detected in at least $25\%$ of frames (the natural break in the per-clip detection rate, \cref{S-sec:appendix-corpus}) and at least four frames remain, regardless of coding status, which gives $5{,}867$ clips from 674 children. In Study~A this sample includes $423$ clips the raters had rejected as uncodable, which our validation does not cover. The success clips of Studies~A and~B serve as the reference for the error-versus-success comparison.

\paragraph*{Human coding} Two trained raters coded valence on a five-point scale anchored by the behavioral coding scheme of~\cite{bryce2026tracing} (levels \emph{very negative} to \emph{very positive}, each with concrete indicators spanning face, posture, arm gestures, and silently articulated vocalizations (no audio was recorded); anchors and indicator lists in their supplementary Appendix~B). As is usual in annotation, the scheme was refined over pilot rating rounds before the final pass (\cref{S-sec:appendix-corpus}). Both raters coded a 52-clip reliability subset (ICC$(2,1)\!=\!.819$ \cite{fleiss1979intraclass,koo2016guideline}), and each of the remaining clips was coded by one rater. Raters were blind to the item and to whether the answer was correct \cite{bryce2026tracing}, so the ratings carry no knowledge of the feedback valence. Two protocol details, taken directly from the codebook, matter throughout this work: raters were instructed that \emph{the first reaction is decisive}, and the codebook notes as an occasional pattern a ``short negative reaction before transitioning to positive (masking, smiling it away $\rightarrow$ display rules)'', which is thus rated by the negative reaction, not the masking smile. Children additionally self-reported valence and arousal (9-point scales) after each feedback event in Study~A and in the first program section of Study~B. The codebook, the raters' training and the resulting $5{,}243$ labels are the program's own measurement instrument; this work treats them as the criterion against which an automatic one is calibrated, and \cref{sec:codebook} rebuilds the scheme itself as a model.

\section{Method}
\label{sec:method}

\paragraph*{Pipeline} WebM recordings with irregular frame timing and often missing frame-rate metadata are re-encoded to a constant 30\,fps (H.264) and processed by a file-based orchestration server \cite{hallmen2025discover} that provides the following models as ready-to-run modules: BlazeFace \cite{bazarevsky2019blazeface} detects the face and predicts bounding boxes; on the thus detected face crop, EmoNet \cite{toisoul2021emonet} yields per-frame valence and EmotiEffLib \cite{savchenko2021facial} per-frame valence and a $1280$-d embedding. Outside the server, DINOv3 \cite{simeoni2025dinov3} embeds the same crops ($384$-d) as a general-purpose reference, and MediaPipe Tasks \cite{lugaresi2019mediapipe} runs on the full frame: BlazePose (33 body landmarks), the face mesh with 52 blendshapes, and head-pose matrices. All models run locally on one consumer GPU (RTX 4090) for privacy (\cref{sec:intro}). All backbones stay frozen: every supervised model in this work is a shallow head trained on extracted frozen features (clip-pooled, or per frame for one stream, \cref{sec:readouts}), never on raw video, and no backbone is fine-tuned.

\paragraph*{Per-frame streams}
\label{sec:head}
\label{sec:readouts}
EmotiEffLib's shipped classifier gives per frame the probabilities of the eight AffectNet classes \cite{mollahosseini2017affectnet} (neutral, happy, sad, surprise, fear, disgust, anger, contempt) and a valence estimate; EmoNet gives a class label and valence. Two linear heads refit on EmotiEffLib's frozen $1280$-d features, one child-recalibrated on public child face sets and one adult-only \cite{hallmen2026faceanywaymultimodelaudit} (\cref{S-sec:appendix-head}). The nested selection (\cref{sec:protocol}) chooses among five candidate streams: (i)~EmotiEffLib's shipped probabilities with its native valence, (ii)~EmoNet's label with its native valence, and the (iii)~shipped, (iv)~child-recalibrated and (v)~adult-only EmotiEffLib probabilities, each with the categorical valence proxy below. Categorical structure on child faces is recoverable from frozen features while dimensional valence regression is not \cite{hallmen2026faceanywaymultimodelaudit}, so for the per-frame trajectories we also read valence off each head's emotional categories through the fixed and intuitive difference $P(\text{happy})-P(\text{sad})-P(\text{anger})$, set a priori and fitted to nothing in this corpus; it is one defensible read-out among several, not a validated valence scale. The sensitivity analysis (\cref{sec:construct}) runs three alternatives on each of the three heads: AffectNet expected valence (the class probabilities weighted by AffectNet's per-class valence means), a linear map from the eight probabilities fitted to Study~B's ratings, and the same map cross-fitted on Studies~A and~B. With native EmoNet and EmotiEffLib valence and a per-frame ridge from the EmotiEffLib embedding to the clip ratings, every clip is thus read out in 15 ways ($3$ heads $\times$ $4$ read-outs, plus $3$; \cref{S-sec:appendix-index}).

\paragraph*{Codebook cues}
\label{sec:cues}
The raters' codebook lists concrete behavioral indicators per scale level. We operationalized them as 26 cue definitions on the MediaPipe outputs: 17 facial cues from the blendshapes, which an expert-consensus mapping aligns with FACS action units \cite{ekman1978facs,turrisi2026blendshape}, and 9 head, gaze and upper-body cues from head pose and pose landmarks. Examples are jaw-opening dynamics as a visible correlate of the codebook's silently articulated vocalizations (the recordings carry no audio), lower-lip shrug, brow knit, head-back, and nod energy. The facial cues are summarized by mean and 95th percentile over the full clip and over the first-reaction window (3\,s long; its start, $0$--$3$\,s after feedback onset, chosen by nested cross-validation, \cref{sec:protocol}), the other cues once per clip: 77 features (\cref{S-sec:appendix-recipe}).

\paragraph*{Pooling}
\label{sec:pooling}
Per clip we keep the frames with a confident face detection (BlazeFace confidence ${\ge}\,.5$) and pool each per-frame channel over them, with statistics fixed by the channel's dimensionality as a convention, not selected. The zero-shot valence streams are scored by their clip mean. In the instrument, the valence of the selected stream enters with five statistics (mean, standard deviation, minimum, maximum, last-minus-first change) and the eight class probabilities with mean and standard deviation (SD, per dimension over the clip's frames), 21 features in all; the embeddings enter with mean, or mean and SD where stated, which keeps the block width tractable at this sample size. Window features add, over all frames, the same valence stream's mean in 1 and 2\,s windows starting 0--2\,s after onset and the minimum, maximum and signed extreme of its loess-smoothed \cite{cleveland1988locally} trajectory over the first 2, 3 and 4\,s (19 features). The instrument is a ridge regression \cite{hoerl1970ridge} over five feature blocks: probabilities and valence (21), window features (19), full-clip facial cues (34), first-reaction facial cues (34) and head, gaze and body cues (9), 117 features in total.

\paragraph*{Evaluation protocol}
\label{sec:protocol}
Heads are ridge regressions on the raw 1--5 ratings (\cref{S-sec:appendix-recipe}); window features undefined on short clips are set to zero. Unless stated otherwise, validation is 10-fold cross-validation grouped by child, with standardization, ridge penalty and principal component analysis (PCA) fitted on the training folds only; Pearson's $r$ and Lin's $\ccc$ \cite{lin1989concordance} are computed on the pooled out-of-fold predictions. Intervals are $95\%$ percentile intervals from $2{,}000$ bootstrap resamples clustered by child, over the stored out-of-fold predictions, and differences between configurations are paired over the same resamples. Cross-study transfer refits on all clips of one coded study and scores the other, whose children are disjoint. The design is chosen by nested cross-validation: inside each of the ten outer folds, a 5-fold child-grouped inner cross-validation on the training children selects the feature blocks (all subsets of the five blocks), the first-reaction window start ($0$--$3$\,s) and the per-frame stream behind the probability and window blocks (the five candidates of \cref{sec:readouts}) by maximizing the inner pooled $r$, so no selection step sees the test children.

\paragraph*{Trajectory index}
\label{sec:indexdef}
The published index \cite{pickal2026multimodally} flags an error clip when the cumulative positive change of its smoothed within-clip EmoNet valence trajectory exceeds $.25$, and is a child's mean flag over error clips. We recompute it with the published smoothing on the $5{,}867$ error clips of \cref{sec:data}. For a fair comparison across input streams, each stream's threshold is re-solved to the published index's firing rate on these clips ($20.8\%$; sweep in \cref{S-sec:appendix-index}), and three further rules also register downward excursions and returns. Each group contrast is a person-level experimental-minus-control effect size per study, pooled over the $k\!=\!3$ studies by a DerSimonian--Laird random-effects model \cite{dersimonian1986meta} with a modified Knapp--Hartung interval \cite{knapp2003improved,rover2015hartung}. Benjamini--Hochberg (BH) false-discovery-rate correction \cite{benjamini1995controlling} runs over the declared family of 60 contrasts, every stream and read-out under the four rules.

\section{Validation Against Human Ratings}
\label{sec:validation}

\begin{figure}[t]
  \centering
  \includegraphics[width=\columnwidth]{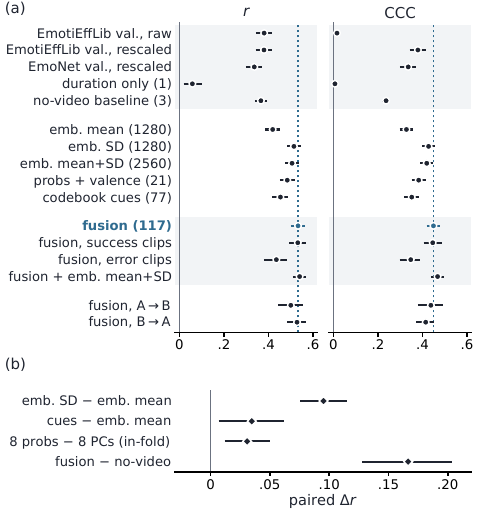}
  \caption{Agreement ($r$, $\ccc$) with the human 1--5 ratings ($5{,}243$ clips, 518 children; 10-fold CV grouped by child), $95\%$ child-clustered bootstrap intervals. (a)~Validation ladder; dashed: deployed fusion. Rescaled: matched to the ratings' mean and SD on the training folds. (b)~Paired differences in $r$; 8 probs: the child-recalibrated head's class probabilities; PCs: principal components of the mean-pooled embedding, fitted in-fold. Exact values: \cref{S-tab:ladder-exact}.}
  \label{fig:ladder}
\end{figure}

All results are scored against the valence ratings of Studies~A and~B under the protocol of \cref{sec:protocol}. The deployed design was chosen by child-grouped cross-validation inside each training fold, and all ten outer folds chose the same design: all five blocks, a first-reaction window from $1.0$ to $4.0$\,s, and native EmotiEffLib's probabilities with its valence. Because every fold selected the same design, the nested out-of-fold scores are estimates of the deployed instrument itself (\cref{S-sec:appendix-recipe}). \Cref{fig:ladder}a shows each configuration's agreement; differences between configurations are read from paired tests on the same clips (\cref{fig:ladder}b), since the marginal intervals of correlated rows overlap even where the paired difference is clear. Exact values for every row, with Spearman $\rho_s$, are in \cref{S-tab:ladder-exact}.

\subsection{Untrained streams and an affine baseline}
Without any training on this population, clip means of the native valence outputs correlate with the ratings at $r\!=\!.34$ (EmoNet) and $r\!=\!.38$ (EmotiEffLib), and the child-recalibrated categorical proxy (\cref{sec:readouts}) at $r\!=\!.32$. In native units these streams are not on the rating scale ($\ccc\!\approx\!.02$), reflecting a scale mismatch rather than a ranking failure. Linearly rescaling each stream so that its mean and SD equal those of the ratings (both estimated on the training folds) leaves $r$ unchanged and makes $\ccc$ equal to $r$, the highest $\ccc$ any linear rescaling can reach: $.380$ $[.342,.415]$ for EmotiEffLib, $.336$ $[.299,.372]$ for EmoNet and $.319$ $[.281,.355]$ for the proxy (least-squares calibration in \cref{S-sec:appendix-ladder}). Rescaled EmotiEffLib valence is therefore the strongest untrained baseline. Child self-reports, a different construct (experience rather than observed expression), correlate with the ratings at $r\!=\!.25$ ($3{,}904$ clips; \cref{S-sec:appendix-triangle}).

\subsection{Temporal pooling}
\label{sec:poolingresults}
How a frozen backbone's frames are pooled over the clip matters as much as which backbone is used: the standard deviation (SD) of the EmotiEffLib embedding over a clip's frames predicts the ratings better than its mean ($r\!=\!.514$ against $.419$, paired $\Delta r\!=\!+.095$ $[+.076,+.116]$), and better than any other single statistic we fit (maximum $.499$, minimum $.458$, last-minus-first change $.320$; \cref{S-tab:ladder-exact}). SD is invariant to frame order, so this result shows that within-clip variability carries information about the rating, not how the reaction unfolds in time. Extreme values add nothing detectable on top of the deployed head: extending its pooling with extreme-value statistics (155 features) moves it from $r\!=\!.533$, $\ccc\!=\!.450$ to $.536$ and $.454$, paired intervals including zero (\cref{S-tab:ladder-exact}).

Pooling also decides how representations compare. As the pipeline pools them (\cref{sec:pooling}), the deployed 21 probability and valence features, with the class probabilities pooled by mean and SD, lead the mean-pooled 1280-d embedding they are computed from ($\Delta r\!=\!+.066$ $[+.045,+.087]$), but adding the embedding's SD to its mean is worth $+.087$ $[+.071,+.103]$ and can reverse such orderings: the child-recalibrated head's probabilities (also mean and SD) lead the mean by $+.037$ $[+.014,+.058]$ but trail mean and SD by $-.050$ $[-.071,-.030]$. At matched pooling \emph{and} matched width, that head's eight probabilities beat eight principal components of the same mean-pooled embedding by $\Delta r\!=\!+.031$ $[+.012,+.050]$. A categorical bottleneck is thus an efficient eight-dimensional summary of an affect backbone, but it does not replace the backbone's SD.

Child-specific recalibration does not improve rating prediction. Among the child-recalibrated, adult-only and shipped EmotiEffLib heads, EmoNet, and EmotiEffLib with its native valence, the nested selection picks the shipped EmotiEffLib head with its native valence in all ten folds, which gains $\Delta r\!=\!+.021$ $[+.011,+.033]$ over the child-recalibrated head in the same design (shipped probabilities alone: $+.015$ $[+.006,+.024]$; \cref{S-sec:appendix-recipe}). Recalibration raises categorical accuracy on child faces \cite{hallmen2026faceanywaymultimodelaudit}, not rating prediction.

\subsection{The deployed instrument}
\label{sec:heads}
\begin{figure}[t]
  \centering
  \includegraphics[width=\columnwidth]{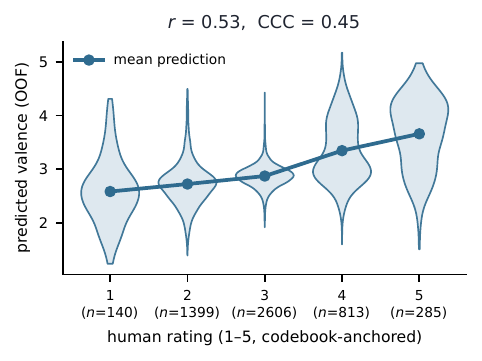}
  \caption{Out-of-fold predictions of the deployed instrument per human rating level ($5{,}243$ clips, 10-fold CV grouped by child). Line: conditional mean prediction.}
  \label{fig:agreement}
\end{figure}

We deploy a ridge head over 117 named features (emotion probabilities and valence, timing windows and codebook cues; \cref{sec:pooling}), so that every input is a quantity a psychologist can inspect or code. It reaches $r\!=\!.533$ $[.501,.563]$ and $\ccc\!=\!.450$ $[.419,.480]$. Over rescaled EmotiEffLib valence, in-population training adds $\Delta r\!=\!+.153$ $[+.128,+.178]$ and $\Delta\ccc\!=\!+.070$ $[+.045,+.094]$; the $\ccc$ gain is smaller because the ridge head's own predictions are compressed. The predictions order the scale correctly but compress its range (\cref{fig:agreement}): the conditional mean prediction rises monotonically across the five rating levels but spans only $2.6$--$3.7$, which is what separates $\ccc$ from $r$; the scores support comparisons between groups of clips or children, not decisions about an individual child. At levels 4 and 5 the predictions form two modes (Gaussian mixture: $2.96$ and $3.92$ at level 4, $3.05$ and $4.11$ at level 5; \cref{fig:agreement}), which follow the smile cue (it explains $55\%$ of their variance) and not feedback condition or study: positive clips without a detectable smile are predicted as neutral, since there the features register expressiveness but not its sign.

The facial features add information beyond what is known without video. Clip duration alone reaches $r\!=\!.058$. Feedback condition, which the instrument never sees, reaches $r\!=\!.361$ on its own; study and duration add $.005$ ($r\!=\!.366$, $\ccc\!=\!.237$), and the instrument exceeds this no-video baseline by $\Delta r\!=\!+.167$ $[+.128,+.204]$. Within feedback conditions the same out-of-fold predictions reach $r\!=\!.532$ $[.492,.569]$, $\ccc\!=\!.446$ $[.405,.486]$ on success clips and $r\!=\!.435$ $[.380,.483]$, $\ccc\!=\!.348$ $[.298,.390]$ on error clips. Within error clips, where a constant condition carries no information, the instrument thus keeps most of its agreement; this is the value that counts for error-feedback research (a separately refitted error-only model in \cref{S-sec:appendix-ladder}).

Appending the 1280-d embedding helps or hurts according to how it is pooled. Its mean alone lowers $r$ ($-.032$ $[-.045,-.018]$); its mean and SD reach $r\!=\!.540$, $\ccc\!=\!.468$, a gain that is clear in $\ccc$ ($+.019$ $[+.004,+.034]$) but not in $r$ ($+.007$ $[-.009,+.024]$). Adding $2{,}560$ uninterpretable embedding inputs to the 117 named features thus gives no clear gain in ranking.

\begin{figure}[t]
  \centering
  \includegraphics[width=\columnwidth]{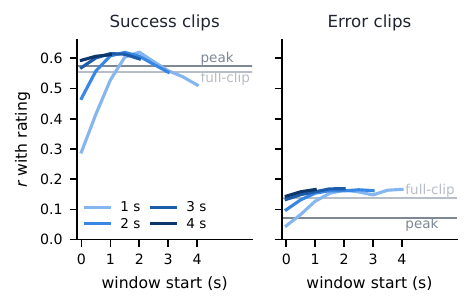}
  \caption{Correlation of the human rating with EmotiEffLib native valence (the deployed stream) averaged over a sliding window, by window start and window length (line shade), on clips with at least 5\,s of confident detection ($361$ success, $471$ error). Grey: full-clip mean and peak-expression window.}
  \label{fig:psychophysics}
\end{figure}

In an exploratory window analysis on the deployed stream (\cref{fig:psychophysics}), the ratings agree best with the period about 1--4\,s after feedback onset. On success clips, the first-reaction window chosen by the nested selection (3\,s from a $1.0$\,s start, \cref{sec:cues}) reaches $r\!=\!.616$, against $.575$ for the peak-expression window and $.555$ for the full-clip mean; the 1, 2 and 4\,s windows peak at starts between $1.0$ and $2.0$\,s at the same level ($r\!=\!.61$--$.62$). This fits the codebook's first-reaction rule plus a feedback-processing latency. The timed features add to the instrument: a head on the 64 untimed features (whole-clip statistics: probabilities and valence, full-clip facial cues, head, gaze and body cues) reaches $r\!=\!.508$, $\ccc\!=\!.411$, adding the 19 window features (timed from feedback onset) gives $.527$ and $.442$, and adding the 34 first-reaction cue features gives the deployed $.533$ and $.450$. The window curve itself is a population-level association that does not identify the rated moment in individual clips, and on error clips it is weak and flat ($r\!\approx\!.15$--$.17$ for every window from a $1.5$\,s start) and carries no rank relationship (\cref{S-sec:appendix-psychophysics}). Error-clip ratings mostly separate mild negativity from neutrality, which a single valence stream barely registers; the full instrument reaches $r\!=\!.435$ there.
\label{sec:psychophysics}

Trained on Study~A and tested on the 200 children of Study~B, the instrument reaches $r\!=\!.500$, $\ccc\!=\!.438$; the reverse direction gives $r\!=\!.528$, $\ccc\!=\!.415$. Selecting stream and window start on the source study alone returns the same design for A$\rightarrow$B and a later window start for B$\rightarrow$A ($r\!=\!.503$, $\ccc\!=\!.411$). Compared with a head trained by cross-validation within the target study and scored on the same clips, the paired differences are small in both directions, with intervals that include zero in rank agreement ($\Delta\rho_s\!=\!+.014$ $[-.012,+.039]$ and $+.003$ $[-.016,+.022]$) and in $r$ ($+.024$ $[-.001,+.046]$ and $-.014$ $[-.032,+.002]$). The $\ccc$ differences ($+.055$, $-.044$) are opposite in direction; their direction follows the larger training set, an association that this design cannot separate from the change of study (\cref{S-sec:appendix-agreement}). Transfer thus preserves rank agreement, on which relative uses (correlations, condition or group contrasts) depend; the absolute scale shifts with the training data.

\subsection{The coding scheme as a model}
\label{sec:codebook}
The codebook's indicators range from very negative (e.g. throwing up the arms, eye rolling) through somewhat negative (shoulders dropping, mouth corners down, brows drawn together, lips pressed, head tilted back) to somewhat positive (mouth corners up, grinning, sitting up, nodding) and very positive (cheering, fidgeting with joy). A ridge model on the 77 features of its 26 operationalized cues (\cref{sec:cues}) alone reaches $r\!=\!.454$, above the mean-pooled 1280-d embedding ($r\!=\!.419$; paired $\Delta r\!=\!+.035$ $[+.007,+.062]$) at a sixteenth of its width. Operationalized as cues, the codebook's visible indicators thus yield an inspectable predictor phrased in the raters' own vocabulary. Many of them are also general valence signals, and a cue's weight in the model need not be its weight in the raters' judgments, which the data do not record.

The cue model is carried by the face. In a post-hoc leave-one-cue-out, five of the 26 cues survive BH correction: four facial ones, the smile ($\Delta r\!=\!-.067$), jaw opening ($-.024$), lower-lip shrug ($-.009$) and lip pucker ($-.007$), and nod energy ($-.012$) as the only head cue; no body cue does. In the full instrument, removing any single cue lowers $r$ by at most $.008$ and no loss survives BH, because the class probabilities and the other cues carry overlapping information (\cref{S-sec:appendix-channels}). Body and gesture cues add almost nothing in this corpus (removing all body-derived predictors changes $r$ by $-.004$ $[-.008,+.000]$, \cref{S-tab:channels}), which reflects the recording conditions more than bodily expression: recording took place under everyday classroom conditions, so posture, lighting and framing vary from clip to clip, the child taps the tablet to reveal and to dismiss the feedback, and wrists are detected on only $26\%$ of frames. Whether body cues help under controlled recording remains to be determined.

\section{Exploratory Trajectory Indices}
\label{sec:construct}
\label{sec:application}

\begin{figure}[t]
  \centering
  \includegraphics[width=\columnwidth]{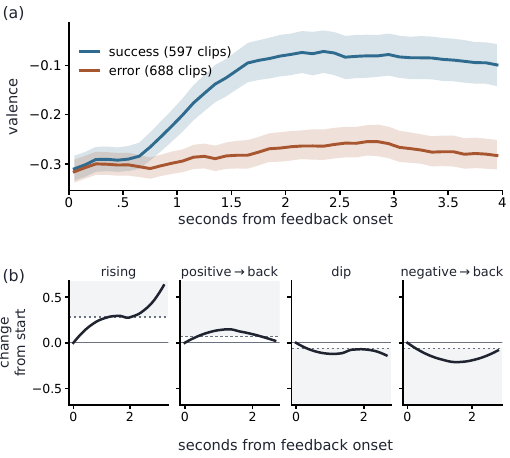}
  \caption{Per-frame EmotiEffLib native valence, one of the $15$ streams the index rule is applied to. (a)~Mean after success and error feedback (Studies~A and~B, clips of at least 4\,s), $95\%$ child-clustered bootstrap bands. (b)~One typical firing clip per rule (smoothed change from clip start), with the matched threshold (dashed): a clip fires on reaching the shaded side; the $\rightarrow$back rules also need a return of the same size from the extremum.}
  \label{fig:trajectories}
\end{figure}

\begin{figure}[t]
  \centering
  \includegraphics[width=\columnwidth]{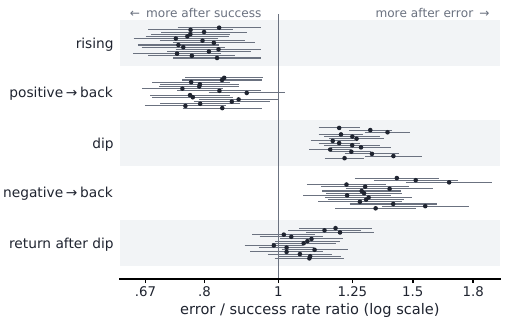}
  \caption{Error-over-success rate ratio per shape rule at the matched operating point ($20.8\%$ firing on the index sample's error clips), Studies~A and~B; above 1: more often after error. Negative$\rightarrow$back is a dip followed by a return, so its ratio is the dip ratio times the return-after-dip ratio. Study-stratified log-Poisson, child-clustered $95\%$ intervals, log scale; each dot is one of $15$ per-frame valence read-outs applied to the same $5{,}243$ coded clips ($518$ children), its interval computed from all of them; the $15$ are a sensitivity analysis, not replications.}
  \label{fig:shapes}
\end{figure}

Applied to the per-frame valence read-outs, the index is computable for every study; its experimental-minus-control differences are positive but not significant, and extending it with rules for downward excursions shows that a dip in valence marks error feedback, while the return after a dip is not error-specific. The \emph{emotion regulation index} \cite{pickal2026multimodally} was introduced in Study~B as a behavioral indicator of adaptive affective-motivational reactions to errors. On each error-feedback clip it flags positive regulation, operationalized as a cumulative rise of more than $.25$ in the smoothed EmoNet valence \cite{toisoul2021emonet}, whether from negative to neutral or from neutral to positive, and it averages the flags per child; in Study~B it was related to knowledge acquisition. Regulation is presented there as one possible reading of the rise, which may also reflect a passively fading reaction. We apply the same rule, with the published smoothing, to each of the 15 per-frame valence read-outs of \cref{sec:readouts}, and ask two exploratory questions: does the index separate the experimental from the control group, and which trajectory shapes are enriched after error feedback? A fixed value is a different operating point on differently scaled trajectories: on the same $5{,}867$ error clips, the published $.25$ flags $20.8\%$ for EmoNet, $23.5\%$ for EmotiEffLib and $26.4\%$ for the child-recalibrated stream. We therefore re-solve each stream's threshold to flag $20.8\%$, the published index's own rate. \Cref{fig:trajectories}b shows what the rules flag on typical clips at this operating point. This aligns firing frequency; it does not establish equivalent validity, and other target rates are in \cref{S-sec:appendix-index}.

\paragraph*{Group contrast}
Study~B carries no group manipulation, so the between-group contrast uses Studies~A, C and~D ($674$ children). Per-study effects are pooled as in \cref{sec:indexdef}; the $15$ read-outs under four rules (rising, positive$\rightarrow$back, negative$\rightarrow$back, either return) form one BH family of $60$ contrasts. At the matched operating point the rising-rule group effects are positive in every stream ($+0.08$ to $+0.20$) but not distinguishable from zero with three studies; positive$\rightarrow$back ($-0.02$ to $+0.20$) and either return ($+0.02$ to $+0.16$) lean the same way, negative$\rightarrow$back lies near zero ($-0.10$ to $+0.01$), and none of the $60$ contrasts survives BH (smallest $q\!=\!.762$). Adjusting each stream for its own expressivity (mean amplitude and clip length) gives rising-rule effects of $-0.03$ to $+0.12$, again none significant; whether amplitude reflects a trait or part of the manipulation's effect cannot be separated here. Per-study effects, read-out sensitivity and all cells are in \cref{S-fig:forest}, \cref{S-tab:e53} and \cref{S-sec:appendix-amplitude}.

\paragraph*{Error versus success feedback}
\label{sec:specificity}
The index is defined on error clips; applying the same rules to success clips shows what each responds to. On average, facially expressed valence rises over the first two seconds after success feedback and stays flat after error feedback (\cref{fig:trajectories}a). Only Studies~A and~B have success-feedback recordings, so this comparison uses their $5{,}243$ coded clips; each range below spans the 15 read-outs of these same clips, each estimated on all of them (\cref{fig:shapes}, \cref{S-tab:shapes}). The published rising rule, defined on error clips, also fires on success clips, where rises are more common (ratio $0.73$--$0.84$), and so does positive$\rightarrow$back ($0.75$--$0.91$; $14$ of $15$ intervals below $1$). Negative$\rightarrow$back, a dip followed by a return toward baseline, fires more often after error ($1.23$--$1.67$), and so does the dip itself ($1.17$--$1.41$), with the same direction in each study separately (Study~A $1.20$--$1.40$, $15$ of $15$ intervals above $1$; Study~B $1.10$--$1.44$, $14$ of $15$). Given a dip, the return is not reliably more frequent after errors ($0.99$--$1.20$; after adjustment for clip length and dip depth none of the $15$ contrasts reaches $p\!<\!.05$). Error feedback is thus marked by the dip, consistently across read-outs and in both studies; the return that follows is not reliably error-specific. Excluding the $423$ rater-rejected Study-A error clips from the index sample leaves the conclusions unchanged (0/60 contrasts survive correction, smallest $q\!\ge\!.73$; \cref{S-sec:appendix-e62}). A regulation index built on this pipeline would therefore condition on the dip and characterise the return (timing, extent, level reached); testing it as regulation needs human coding of regulation and a preregistered analysis.

\section{Discussion, Limitations, Ethics}
\label{sec:guidelines}

\paragraph*{Discussion} Building and validating the instrument yields six recommendations for other affect-coding deployments: (1)~Match operating points before comparing instruments: re-solve every stream's threshold to the published index's firing rate on the same error clips, which aligns marginal frequency, though not validity. (2)~Report index results across read-outs, because effect sizes vary with the valence stream ($+0.08$ to $+0.20$ here). (3)~Report amplitude-adjusted estimates alongside unadjusted group contrasts on a threshold index; amplitude may itself reflect the manipulation (\cref{S-sec:appendix-amplitude}). (4)~Read the annotation codebook as a specification: its timing rules and exclusions define what a clip label means, and the instrument should target the same window. (5)~Inherit the original studies' clip screening \cite{bryce2026tracing,pickal2026multimodally}, and give unscreened recordings a codability check of their own: face detection confidence alone does not reproduce the screen (\cref{S-sec:rejects}). (6)~Score every ablation inside the deployed stack: a gaze anchor that nested selection picks consistently on a stripped head lowers the full fusion's agreement (\cref{S-sec:appendix-gaze}).

\paragraph*{Limitations} All four studies use one tablet learning environment covering Math and German, with children of one age group from one country. Error clips arise only where children erred, so frequent errors weigh more; for Studies~C and~D only error-feedback recordings were available. The trajectory index is not validated against coded regulation: the corpus carries clip-level valence ratings, not regulation codes or frame-level labels, so agreement with observer valence does not validate what the trajectory represents. The index group contrast rests on $k\!=\!3$ studies, which leaves between-study heterogeneity poorly determined. A subgroup audit finds no detectable difference in agreement by gender or home language ($\Delta r\!=\!+.004$ and $-.026$; the intervals exclude gaps larger than about $.10$--$.12$ in $r$ but not smaller ones); skin tone is unrecorded and not reliably recoverable in this adversarial recording setting (\cref{S-sec:appendix-audit}).

\paragraph*{Ethics} Participants are minors recorded in classrooms. The original studies \cite{bryce2026tracing,pickal2026multimodally} were approved by a university ethics committee (approval no.\ PHW20230801) and the responsible authority (approval no.\ 40.1-5038-2/6); parents gave written informed consent; in Studies~A and~B video recording was optional on top of participation, so their video samples are self-selected subsets of the participants; in Studies~C and~D it was a condition of participation; withdrawal was possible at any time, and children gave no formal assent, but where parents left the decision to the child, the child decided on site. No model is trained on raw video: backbones are frozen and not fine-tuned, supervised shallow heads are trained on extracted features, and the valence instrument makes no identity, demographic or clinical predictions. The released code and head contain no per-child data, while video, extracted features and labels stay on institutional storage. Automatic affect measurement of children carries misuse potential \cite{stark2021ethics,andrejevic2020facial}; our validation supports aggregate, study-level research use, not individual decisions.

\section{Conclusion}
\label{sec:conclusion}

The research program now has a validated instrument, released for research use, that approximates its human valence coding at scale. Without training on this population, frozen, openly available backbones reach $r\!=\!.32$--$.38$ against the ratings; mapped to the rating scale by a shallow head that adds interpretable codebook cues, and run locally on one consumer GPU, they reach $r\!=\!.53$ ($\ccc\!=\!.45$) on held-out children, in a design that nested selection chose in all ten folds, and transfer between studies in both directions. Three implications follow. The video carries information beyond the feedback condition, also within error clips ($r\!=\!.435$). How frames are pooled within a clip materially changes both performance and the ordering of representations. Further, the codebook cues let psychologists read each prediction in the terms of their own coding scheme. Concretely, this enables automatic valence estimates for the program's uncoded studies, including Studies~C and~D, backed by codability screening and transfer checks; computing error-locked valence trajectories for every processed clip, in which a negative dip consistently marks error feedback; and testing trajectory indices at the level of children and lessons across the whole program. The next step is to annotate the trajectories themselves, in particular whether a child returns toward baseline after a dip, so that a regulation index conditioned on the dip can be validated against labels and a criterion of its own.

\ifFGfinal
\section*{Acknowledgment}
This work was partially funded by the Deutsche Forschungsgemeinschaft (DFG, German Research Foundation), project number 490909448.
We used LLM coding assistants (Claude, Codex) for code and writing; no labels, data, or experimental results were LLM-generated, and all decisions and responsibility rest with the authors.
\fi

{
    \small
    \bibliographystyle{ieee}
    \bibliography{main}
}

\end{document}